\documentclass[%
reprint,amsmath,amssymb,aps,prl,superscriptaddress,longbibliography,
floatfix,
nobalancelastpage
]{revtex4-2}

\usepackage{graphicx}
\usepackage{dcolumn}
\usepackage{bm}
\usepackage{epstopdf}
\usepackage{float}
\usepackage{braket}
\usepackage{dsfont}
\usepackage{amsmath}
\usepackage{siunitx} 
\usepackage[italicdiff]{physics}
\usepackage[T1]{fontenc}
\usepackage[dvipsnames]{xcolor}
\usepackage{color,soul}
\usepackage{lipsum}
\usepackage[colorlinks=true, allcolors=blue]{hyperref}
\usepackage[utf8]{inputenc}
\DeclareUnicodeCharacter{2212}{-} 
\DeclareUnicodeCharacter{00A0}{~}  

\newcommand{\dit}{D_{\mathrm{it}}(E)}
\newcommand{\vth}{V_{\mathrm{th}}}
\newcommand{\vbc}{V_{\mathrm{bc}}}
\newcommand{\tf}{T_{\mathrm{f}}}
\newcommand{\nit}{n_{\mathrm{it}}}

\graphicspath{{figures/}}

\begin{document}

\title{Extracting interfacial defect densities in Si/SiGe spin-qubit structures using bias cooling}

\author{Habitamu Y.Walelign}
\affiliation{Department of Physics and Astronomy, University of Rochester, Rochester, NY 14627, USA}
\affiliation{University of Rochester Center for Coherence and Quantum Science, Rochester, NY 14627, USA}
\author{Lokendra S. Dhami}
\affiliation{Department of Physics and Astronomy, University of Rochester, Rochester, NY 14627, USA}
\affiliation{University of Rochester Center for Coherence and Quantum Science, Rochester, NY 14627, USA}

\author{John M.Nichol}
\email{john.nichol@rochester.edu}
\affiliation{Department of Physics and Astronomy, University of Rochester, Rochester, NY 14627, USA}
\affiliation{University of Rochester Center for Coherence and Quantum Science, Rochester, NY 14627, USA}

\begin{abstract}
In Si/SiGe spin-qubit heterostructures, interface traps can shift operating voltages, generate hysteresis, and may contribute to charge noise. However, established trap-spectroscopy techniques are difficult to apply directly to undoped accumulation-mode heterostructures at cryogenic temperatures. Here, we introduce an in situ method for determining the energy-dependent interface-trap density in Si/SiGe spin-qubit structures based on measuring shifts in the quantum-well turn-on voltage after cooling under different gate biases. We validate our protocol both in simulation and by measuring the difference in interface defect density of a Si/SiGe field-effect transistor before and after annealing. 
\end{abstract}


\maketitle
Devices like high-mobility transistors and gate-defined quantum dots~\cite{Alferov2001Nobel,Burkard2023Semiconductor} rely on complex semiconductor/metal/insulator stacks to achieve novel electronic functionality through band-structure engineering.
However, the presence of non-crystalline materials and associated interfaces in these stacks inevitably leads to the presence of charge traps. Charge traps, or defects that can change their charge state if the Fermi energy exceeds a certain value in the bandgap, can lead to charge disorder at dielectric/semiconductor interfaces~\cite{Massai2024Impact,Wuetz2023Reducing}. Static and hysteretic disorder can complicate the device tuneup, and fluctuating traps may contribute to charge noise and dephasing in semiconductor spin qubit devices~\cite{Burkard2023Semiconductor,Paladino2014noise,Culcer2009Dephasing,Chan2018Assessment,Freeman2016Comparison,Massai2024Impact}. Quantifying the relevant trap density and energy distribution is therefore important both for process development and for interpreting device-to-device variability.

Conventional interface-state measurements, such as capacitance-voltage measurements, impedance spectroscopy, and charge pumping~\cite{schroder2015semiconductor}, often require doped substrates, elevated temperatures, or device geometries that are not readily available in undoped accumulation-mode heterostructures \cite{Bathen2022Characterization,Groeseneken1984reliable}. Quantum-dot noise spectroscopy~\cite{Dial2013Charge,Connors2022Charge,Connors2019Low,Freeman2016Comparison} and individual-fluctuator measurements~\cite{Ye2024characterization,Albrecht2026Multilevel,Megan2024Spatially,Peters1999Random} provide detailed information about noise properties affecting qubit devices but generally do not directly return an energy resolved trap density, $\dit$. A method that uses the qubit structures themselves, or structures undergoing the same fabrication process, to characterize the trap density would therefore fill a practical characterization gap.

Here we introduce bias-cooled $D_{\mathrm{it}}$ extraction (BCDE) that achieves this for Si/SiGe spin qubit structures. The central idea is that interface traps can equilibrate at room temperature due to the presence of thermally excited charge carriers. At low temperature, however, the trap occupation is frozen, and the quantum well threshold voltage acts as a sensitive detector of the frozen charge at the interface. Repeating the threshold measurement for different  bias voltages during cooling yields the change in trapped charge as a function of bias, which itslef is related to  $D_{\mathrm{it}}$. This technique builds on prior observations that bias cooling can repeatably shift threshold voltages~\cite{Pioro-Ladri2005origin,Diebel2025Impact,Ferrero2024Noise}, and our analysis provides a formal connection between threshold shifts and the density of interface traps. 

\begin{figure*}
    \centering   \includegraphics[width=1\linewidth]{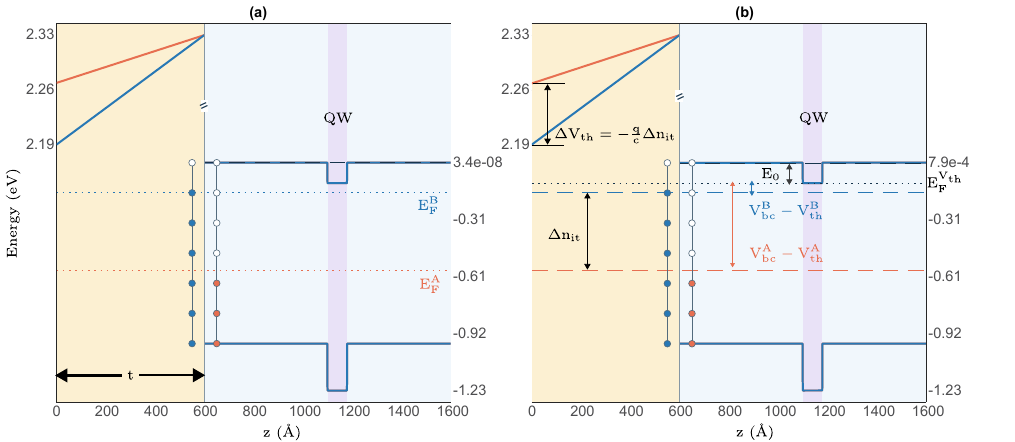}
    \caption{\textbf{BCDE model}. (\textbf{a}) Band profiles of a Si/SiGe heterostructure for two cooling biases A ($V_\mathrm{bc}=0~V$, red) and B ($V_\mathrm{bc}>0$, blue). Empty (filled) circles denote empty (filled) traps.  
    (\textbf{b}) After cooling, the gate voltage is increased to the QW threshold voltage.
    At low temperature, the interface charge is frozen. 
    If no charge accumulates in the semiconductor, the band profile in the semiconductor is the same for both A and B at threshold while the oxide field accommodates the frozen-charge difference. 
     The difference between the bias cool voltage and the threshold voltage gives the Fermi energy at the bias cool voltage, i.e.,  $E_F^A=-E_0-q(\vbc^A-\vth^A)$ and $E_F^B=-E_0-q(\vbc^B-\vth^B)$.
    }
    \label{fig:model}
\end{figure*}

To understand the technique, consider a typical buried-quantum-well (QW) device consisting of a two-dimensional electron gas beneath the surface, an oxide layer of thickness $t$ and dielectric constant $\epsilon$, and a metal gate with voltage $V$, as shown in Fig.~\ref{fig:model}(a). Suppose further that the oxide-semiconductor interface hosts trap levels inside the semiconductor bandgap. (In principle the semiconductor and oxide can also host traps. Here, we assume that the bulk density integrated over the QW depth is smaller than the interface density, and that oxide trap capture and emission times are longer than the typical experimental timescales at the temperatures probed here~\cite{Fleetwood1993Effects}.) Let $D_{\mathrm{it}}(E')$ denote the interface-trap density in units of number of charges per unit area per unit energy at energy $E'$ in the semiconductor bandgap. Assuming that the traps are populated up to an energy $E$ starting from the valence band energy $E_v$, the number density of trapped charges at the interface is
\begin{equation}
n_{\mathrm{it}}(E)=\int_{E_v}^{E}D_{\mathrm{it}}(E')\,dE'.
\label{eq:Nit}
\end{equation}

Thus, if one knows how $n_{\mathrm{it}}(E)$ changes with $E$, one can determine $\dit$ by taking a derivative. In BCDE, we change $E$ by applying a voltage bias $\vbc$ to the gate during cool down. At room temperature, interface traps can equilibrate with the Fermi energy $E_F$, which depends on the gate voltage ($V_\mathrm{bc}$) such that $E= E_F^{\vbc}$. The Fermi energy will also depend on the QW threshold voltage $\vth$, which itself depends on the density of trapped charge, as we discuss below. At low temperatures, and for defect levels away from the band edges, the electron/hole capture/emission times are significantly suppressed such that $E$ no longer depends on gate voltages, and the trap occupation is effectively frozen.  In BCDE, we take advantage of this scenario by sweeping $V$ at low temperature and using $\vth$ as a meter for the trapped charge at the interface.  

Let us consider a simple model of the QW heterostructure that neglects any charge except at the interface when $V<\vth$. Then, the electric field in the semiconductor is zero everywhere when $V<\vth$. Because of the capacitance per unit area of the oxide layer $c=\epsilon/t$, a change in the interface charge $\Delta \nit$ changes the voltage difference accross the oxide according to $\Delta V=-q \Delta \nit/c$, where $q$ is the elementary charge. In this simple model [Fig.~\ref{fig:model} (b)], therefore, we expect that $\Delta \nit$ changes the threshold according to~\cite{wolfe2024control}  
\begin{equation}
    \Delta \vth=-q \Delta \nit/c. \label{eq:charge_balance}
\end{equation}
Thus, determining how $\vth$ changes with $\vbc$  suffices to determine the corresponding change in the trapped charge.

\begin{figure}
    \centering
    \includegraphics[width=1\linewidth]{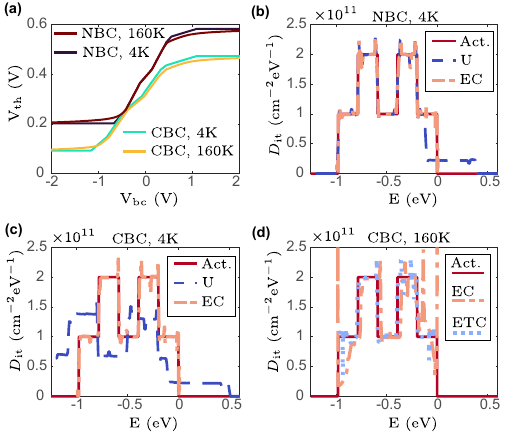}
    \caption{\textbf{Numerical validation.} (\textbf{a}) Simulated threshold voltage, $\vth$, vs. cooling bias, $\vbc$, of a $\mathrm{Si/SiGe}$ heterostructure with a 60-nm $\mathrm{SiO_2}$ dielectric and an Al gate with a Neumann boundary condition (NBC) and the charge boundary condition (CBC) with $\tf=4~\si{K}$ and $\tf=160~\si{K}$. (\textbf{b}) Comparison between the extracted $\dit$ using the uncorrected model (U), and the energy-corrected (EC) model with respect to the actual (Act.) $\dit$ for the NBC with $\tf=4$~K,  (\textbf{c}) for the CBC with $\tf=4$~K and (\textbf{d}) for the CBC at $\tf=160$~K. ETC stands for the energy- and temperature-corrected extraction.
    }
    \label{fig:validation}
\end{figure}

It remains to determine $E$, the energy of the maximum occupied trap level, during cool down. In the following, we define the zero point of the energy to be the conduction band minimum at the interface (see Fig.~\ref{fig:model}). Immediately after cool down and before changing $V$, the Fermi energy is $E_F^{\vbc}$. To find $\vth,$ we increase $V$, and the Fermi energy increases.  In the simple model, when $V<\vth$, changes in $V$ do not alter the charge in the device. Thus, the change in the Fermi energy must equal the elementary charge times the change in the gate voltage. In particular, $E_F^{\vth}-E_F^{\vbc} = q (\vth-\vbc)$. Note also that when $V=\vth$, $E_F$ crosses the QW conduction band, which is an energy $E_0$ below the conduction band level at the interface. Thus,
\begin{equation}
    E=E_F^{\vbc}=-E_0-q (\vth-\vbc).\label{eq:simple_energy}
\end{equation}
Hence, knowledge of the bandstructure, together with $\vth-\vbc$ suffices to determine $E$~[Fig.~\ref{fig:model}~(b)]. By measuring how $V_\mathrm{th}$ changes with $V_\mathrm{bc}$, then, we can reconstruct $\Delta \nit(E)$ and $E$. Combining Eqs.~\eqref{eq:Nit}--\eqref{eq:charge_balance} gives the simple BCDE estimator as
\begin{equation}
\dit=\frac{c}{q}
\left|\frac{d\vth}{dE}\right|.
\label{eq:Dit_simple}
\end{equation}

To validate this simple approach, which ignores all charge except at the interface and in the QW, we numerically simulate this process by self-consistently solving Poisson's equation~\cite{Snider1990self,Schäffler1997High} for the band structure with a fictitious interface density, as shown in Fig.~\ref{fig:validation}, and with a Neumann (zero-slope) boundary condition in the substrate. To simulate the bias cooling process, we fix the gate voltage, populate interface states up to the Fermi level, recalculate the interface charge density, and then iterate this process until the interface charge density no longer changes. With this fixed interface charge, we increase the gate voltage in simulation until the QW density exceeds $10^9/\mathrm{cm}^2$. We associate this gate voltage with $\vth$. We then repeat the process for different bias-cool voltages and use Eqs.~\eqref{eq:Dit_simple} and~\eqref{eq:simple_energy} to extract $\dit$. Figure~\ref{fig:validation}(a) shows the simulated data, and Fig.~\ref{fig:validation}(b) shows the extracted $D_{\mathrm{it}}(E)$ in blue and the actual charge density in red, demonstrating quantitative agreement.
\begin{figure}
    \centering
    \includegraphics[width=1\linewidth]{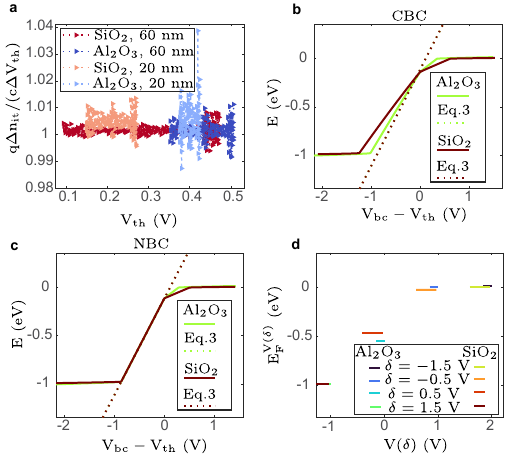}
    \caption{\textbf{Electrostatic calibration.} (\textbf{a}) Simulated ratio of interface trapped charge density, $q\Delta \nit$, to the change in threshold, $c\Delta \vth$, for  both $\mathrm{Al_2O_3}$, and $\mathrm{SiO_2}$ dielectrics with thicknesses $t=$20, and 60~nm. (\textbf{b}) Numerical simulation of how $E_\mathrm{F}^{\vbc}$ changes with $\vth$-$\vbc$ for a CBC and (\textbf{c}) for an NBC for both dielectrics. (\textbf{d}) Numerical simulation of how the Fermi level $E_\mathrm{F}^{V(\delta)}$ changes with threshold voltage. $\delta$ defines the voltage bias below the QW threshold voltage. At a fixed value of $\delta$, $E_F$ does not depend on the threshold voltage.
    }
    \label{fig:numerics}
\end{figure}

Real semiconductor QW structures, however, do not necessarily obey this simple boundary condition, which neglects all charge in the structure except in the QW and interface. A more realistic boundary condition assumes that the energy bands depend on depth in the semiconductor and either reach a fixed value at a certain depth, or that a specific layer in the semiconductor contains enough ionized dopants and can accumulate charge to pin the conduction band at a certain value. (In Si/SiGe structures, for example, the graded buffer layer is expected to contain enough defects to act as such a source of charge.) Both of these boundary conditions explicitly violate the assumptions leading to the threshold calibration [Eq.~\eqref{eq:charge_balance}] and the energy calibration [Eq.~\eqref{eq:simple_energy}]. Below, we refer to the model with ionized dopants as having a ``charge'' boundary condition. Repeating the simulation process for the charge boundary condition now yields results that no longer agree quantitatively with the imposed charge density [Fig.~\ref{fig:validation}(c)]. 

To understand this disagreement, we first test the accuracy of the threshold calibration for the charge boundary condition. Figure~\ref{fig:numerics}(a) shows that $\Delta \vth/\Delta \nit\approx-q/c$ to within a few percent, independent of the $\vth$ values obtained in the simulation, which correspond to total trapped charge densities between $10^{10}$ and $2\times10^{11}$ $\mathrm{cm^{-2}}$. Figure~\ref{fig:numerics}(a) also shows that $\Delta \vth/\Delta \nit$ does not depend on the oxide dielectric constant or thickness.

To test the accuracy of Eq.~\eqref{eq:simple_energy} for the charge boundary condition, we plot the simulated value of $E_F^{\vbc}$ against the value predicted by Eq.~\eqref{eq:simple_energy}, and we find they do not agree as shown in Fig.~\ref{fig:numerics}(b). As a check we show a similar plot for the Neumann boundary condition (NBC) in Fig.~\ref{fig:numerics}(c) and we see good agreement with Eq.~\eqref{eq:simple_energy} in the linear regime. While for the charge boundary condition (CBC), $E_F^{\vbc}$ clearly does not agree with Eq.~\eqref{eq:simple_energy}, we nevertheless hypothesize that  $E_F^{\vbc}$ depends on $\vth-\vbc$, and not $\vth$ and $\vbc$ separately.  To further demonstrate this, we plot in Fig.~\ref{fig:numerics}(d) $E_{F}^{V(\delta)}$ vs. $V(\delta)=\vth-\delta$ for different values of $\vth$ (corresponding to different amounts of trapped charge) and  for different values of the gate voltage offset $\delta$. For a fixed value of $\delta$, $E_F^{V(\delta)}$ remains fixed, regardless of $\vth$, as expected. In practice then, to determine $E$ for a measured value of $\vth$ given a bias cool voltage $\vbc$, we need only numerically calculate $E_F^{V(\delta=\vth-\vbc)}|_{\nit=0}$ at zero interface charge.

An additional complication occurs through the temperature dependence of the energy bands. Thermal occupation of electrons and/or holes at room temperature can induce band curvature that is not present at low temperature. If the trap occupation freezes at a specific temperature $T_{\mathrm{f}}$, above the temperature where $\vth$ is measured, then we need $E_F^{V(\delta=\vth-\vbc)}|_{\nit=0,T=\tf}$. This correction is particularly important near the band edges, where thermal carrier population can be significant~\cite{Raffel2023Importance,Beckers2018Cryogenic}. 

When we include the energy and temperature corrections with the charge boundary condition, we find good agreement between the extracted and actual defect densities [Fig.~\ref{fig:validation}(c),(d)]. In particular, when $T_{\mathrm{f}}$ differs from the measurement temperature, the energy-corrected $\dit$ is distorted near the band edges, and the temperature correction is necessary for good agreement with the actual density [Fig.~\ref{fig:validation}(d)].

We experimentally validate the BCDE process using a field-effect transistor (FET) device fabricated on a Si/SiGe heterostructure. We tested the same device before and after annealing for 15 minutes at 400$^\circ$ C in forming gas. We cool the device in a Lakeshore SHI-950-LT 4-K cryostat with different bias cool voltages. Once the device reaches 4~K, we sweep the gate voltage with a small source-drain bias to find $\vth$. (In this case, we define $\vth$ as the gate voltage where the channel current exceeds 0.5~nA for a source drain bias of $40~\mu$V.) After finding $\vth$, we warm up the device and repeat for a different $\vbc$. For our setup, the entire process takes about 90 minutes per value of $\vbc$. (We have tested an optimized sample holder with a local heater and thermometer, and preliminary measurements indicate that the cycle time can be reduced to about 15 minutes.) With $\vth$ vs. $\vbc$ recorded, we use the extraction procedure described above to compute $\dit$.

\begin{figure}[t]
{\includegraphics[width= 1\linewidth]{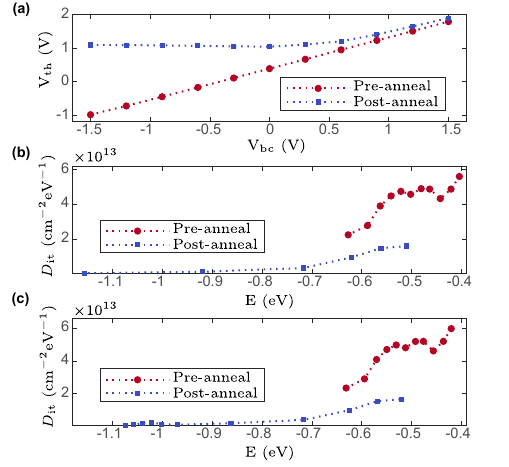}}
\caption{
\textbf{Measuring $\dit$ using bias cooling.} \textbf{(a)} Measurement of  $\vth$ vs. $\vbc$ for an FET before and after annealing. \textbf{(b)} $\dit$ extracted from the values in (a) using the uncorrected process and \textbf{(c)} the energy- and temperature-corrected process assuming $\tf=160~\si{K}$.
}
\label{fig:experiment}
\end{figure}

Figure~\ref{fig:experiment}(a) shows $\vth$ as a function of $\vbc$ for the Si/SiGe FET device before and after annealing. We observe a significant shift in the threshold on annealing, consistent with previous reports of fixed charge in the oxide layer~\cite{Spruijtenburg2016Passivation, Amitonov2018Depletion, Benick2010Effect}. Figure~\ref{fig:experiment} shows the the data as well as the uncorrected (b) and corrected (c) $\dit$ values. In both cases, we find that $\dit$ increases as the energy moves up through the bandgap and is several times lower after annealing, which agrees with our expectation that annealing passivates interface defects. We note that the uncorrected extraction procedure can yield energies below the valence band, and these must be eliminated. The corrected energies all fall within the band gap, as shown in  Fig.~\ref{fig:experiment}(c). (We estimate $\tf$ by finding the temperature below which the current between ohmic contacts vanishes for $\vbc=0~\si{V}$ and a source-drain bias of $40~\mu$V.) 

In summary, BCDE enables extracting interface defect densities in Si/SiGe spin qubit structures. Compared to other methods for measuring $\dit$, BCDE offers several practical advantages. First, it operates in the same cryogenic transport geometry used for quantum-device tuning. Thus, it overcomes the need for separate and doped test structures. Second, it provides a straightforward energy resolved spectrum of $\dit$. BCDE also has clear limitations. BCDE measures only charge that can equilibrate at elevated temperatures and that is frozen at low temperature. BCDE cannot also distinguish interface from oxide or bulk traps. Finally, the absolute energy requires simulation of the bandstructure. Future work could compare BCDE against independent established $\dit$ measurement techniques such as capacitance-voltage or charge-pumping measurements on matched process monitors. Most importantly, for spin-based quantum computing, determining whether $\dit$ correlates with charge noise or static disorder is a critical open question. Future work could also focus on extending the model to distributed oxide or charges, multiple interfaces, and for other structures such as Si/SiO$_2$ devices.

\section{AI Disclosure}
We used AI tools to edit analysis code, check for grammatical errors, and find references. We have verified all AI-generated content, and we take all responsibility for all the results and content in the manuscript.

\section{Acknowledgments}
We thank Mark Gyure and Chris Anderson for helpful discussions. This work was sponsored by the Air Force Office of Scientific Research through Grant No. FA9550-23-1-0710. The views and conclusions contained in this document are those of the authors and should not be interpreted as representing the official policies, either expressed or implied, of the Army Research Office or the U.S. Government. The U.S. Government is authorized to reproduce and distribute reprints for Government purposes notwithstanding any copyright notation herein.


%

\end{document}